\documentclass[acmsmall]{acmart}
\usepackage{multirow}
\usepackage{listings}
\usepackage{subcaption}
\usepackage[T1]{fontenc}
\def\BibTeX{{\rm B\kern-.05em{\sc i\kern-.025em b}\kern-.08emT\kern-.1667em\lower.7ex\hbox{E}\kern-.125emX}}
\usepackage{tabularx}    
\usepackage[utf8]{inputenc}
\usepackage{textcomp}
\usepackage{graphicx} 
\usepackage{xcolor}
\usepackage{footnote}
\usepackage{algorithm}
\usepackage{algorithmicx}
\usepackage{algpseudocode}
\usepackage{makecell}
\usepackage{xspace}
\usepackage{float}
\usepackage{longtable}
\usepackage{subcaption}
\restylefloat{table}
\usepackage{multirow}
\usepackage{url}
\usepackage{mathtools}
\usepackage{booktabs}
\usepackage{longtable}
\usepackage{tablefootnote}
\usepackage{nicematrix, tikz}
\usepackage{adjustbox}
\usepackage{bookmark}
\usepackage{natbib} 
\usepackage{mdframed}
\usepackage{tcolorbox}
\usepackage[table]{xcolor}
\usepackage{float}
\usepackage[inline]{enumitem}

\newtcolorbox{summarybox}[1]{colback=gray!10!white,colframe=gray!120!white,title=#1}

\author{Zainab Masood}
\affiliation{%
  \institution{Prince Sultan University}
  \city{Riyad}
  \country{Saudi Arabia}
}
\email{zmasood@psu.edu.sa}

\author{Chaima Boufaied}
\affiliation{%
  \institution{University of Calgary}
  \city{Calgary}
  \country{Canada}
}
\email{chaima.boufaied@ucalgary.ca}

\title{Aligning Theory and Practice in Undergraduate Secure Software Development Education: A Constructive Alignment Approach}

\begin{document}
\begin{abstract}
A persistent challenge in Secure Software Development (SSD) education is the gap between theoretical instruction and students' ability to apply security practices in real-world software development. This paper examines how constructive alignment principles can guide the iterative design of experiential learning activities to bridge this theory-practice gap in undergraduate SSD education.

We report on a qualitative case study of a standalone undergraduate SSD course delivered over three semesters, prioritizing depth over breadth to trace how alignment evolves within a single course over time, and integrating four types of experiential learning activities i.e., tool-based labs, case studies, research activities, and projects. Each activity was aligned with specific Course Learning Outcomes (CLOs) spanning the secure Software Development Life Cycle (SDLC). Using structured reflection as the analytical lens, we examine each activity type through four dimensions: intended alignment with the CLOs, challenges encountered, reflective decisions and refinements, and evidence of improved alignment across subsequent semesters.

Our findings show that constructive alignment provides both a diagnostic framework for identifying theory–practice misalignment and a structured approach to iterative curriculum refinement. Assessment results demonstrate consistent improvement in students' performance across the experiential learning activities, particularly in assignments and activities that directly assess the intended learning outcomes. Five transferable design principles emerged for SSD educators: prioritizing practical accessibility in tool selection, matching case study complexity to students' domain familiarity, designing research activities to promote curricular currency rather than content coverage, using structured mechanisms to foster collaborative learning outcomes, and benchmarking course content against professional standards to surface curricular gaps.

Collectively, these findings culminate in a constructively aligned framework for experiential SSD education, offering empirical insights into constructive alignment as an analytical lens for iterative curriculum refinement, and practical guidance for the iterative design and refinement of undergraduate SSD curricula.
\end{abstract}

\maketitle
\section{Introduction}\label{intro}

Software security is often treated as an afterthought rather than a core concern throughout development, leaving systems vulnerable to attacks that exploit avoidable flaws~\cite{romero2009later}. Secure Software Development (SSD) addresses this by integrating security practices across every phase of the development lifecycle.

Recognizing this need, educational institutions have begun integrating SSD into undergraduate curricula~\cite{bostonuniv2025msssd, radforduniv2025cis, unisa2025securityfoundations}. However, a persistent challenge remains: the gap between theoretical SSD instruction and students' ability to apply security practices in real-world development contexts. Teaching SSD concepts through lectures alone is insufficient because students need structured opportunities to engage with security tools, realistic scenarios, and authentic development tasks that mirror professional practice. This \emph{theory-practice gap} represents a fundamental curriculum design challenge that existing SSD courses have not fully resolved, motivating the approach taken in this paper.

Constructive alignment~\cite{biggs2011teaching} offers a principled response to this challenge. As a curriculum design framework, it requires that intended learning outcomes, teaching and learning activities, and assessment methods be coherently aligned ensuring what students are expected to learn is directly activated through what they do, and verified through how they are assessed. Applied iteratively, constructive alignment provides a mechanism for systematically evaluating and refining course activities to strengthen the connection between SSD theory and practice.

This paper reports on a qualitative case study examining the application of constructive alignment principles to the iterative design and refinement of experiential learning activities in a standalone undergraduate SSD course, delivered across three semesters. The course integrates four types of experiential activities i.e.,  tool-based labs, case studies, research activities, and projects  each designed to achieve specific Course Learning Outcomes (CLOs) and bridge theoretical SSD concepts with practical application. Through structured reflection on the alignment between CLOs, activities, and assessment outcomes, we examine how each activity type evolved and what design decisions drove that evolution.

\noindent Our \textbf{research question} is:
\begin{quote}
\emph{How does constructive alignment guide the iterative design and refinement of experiential learning activities to bridge theory and practice in undergraduate SSD education?}
\end{quote}

\noindent The \textbf{contributions} of this paper are threefold:
\begin{enumerate}
    \item A constructively aligned SSD learning framework, to our knowledge the first application of constructive alignment as both design and analytical framework in SSD education, integrating four experiential activity types mapped explicitly to CLOs across the full Software Development Life Cycle (SDLC).
    \item Multiple structured reflection cycles, one per activity type, document design challenges, iterative refinements, and alignment improvements across three semesters.
    \item Transferable design principles for SSD educators seeking to strengthen the theory-practice connection in their own courses, and empirical insights into how constructive alignment functions as an analytical lens for iterative curriculum refinement in security-focused computing education.
\end{enumerate}

\noindent\textbf{Paper Structure.} Section~\ref{background} provides background on SSD education and constructive alignment. Section~\ref{related} situates our work relative to prior SSD courses and applications of constructive alignment. Section~\ref{methodology} describes the research methodology. Section~\ref{cdesign} presents the course design under constructive alignment. Section~\ref{findings} reports the four reflection cycles as findings. Section~\ref{assessment} presents assessment outcomes as alignment evidence. Section~\ref{discussion} discusses implications for research and practice and limitations. Section~\ref{conclu} concludes the paper, suggesting future directions.

\section{Background}\label{background}

In the following, we introduce the core concepts underpinning our study: secure software development, constructive alignment, and experiential learning.

\subsection{Secure Software Development}
Software development has traditionally centered on functionality and performance, with security treated as an afterthought or applied inconsistently across the SDLC~\cite{romero2009later}. As cyber threats continue to evolve, this approach has proven insufficient. Attackers routinely exploit software vulnerabilities that arise from missing security considerations during development, such as missing input validation in a signup functionality exposing system to SQL injection~\cite{clarke2009sql} or Cross-Site Scripting (XSS)~\cite{endler2002evolution}. SSD, also known as Software Security Engineering (SSE)~\cite{allen2008software}, addresses this by integrating security practices across every phase of the SDLC, from requirements elicitation through design, implementation, testing, and deployment.

\subsection{Constructive Alignment as a Curriculum Design Framework}

Constructive alignment, introduced by~\citet{biggs2011teaching}, is a curriculum design framework built on two core principles. 

First, students actively construct their own understanding through meaningful cognitive engagement rather than passive reception of information. Second, learning quality improves when the intended learning outcomes, teaching and learning activities, and assessment tasks are coherently aligned, ensuring that what students are expected to learn is directly supported through instructional activities and demonstrated through assessment~\cite{biggs2011teaching}. 

A key strength of constructive alignment is its suitability for iterative refinement. 
When any misalignment is observed through the results of the assessment, student feedback, or instructor reflection, the framework provides a principal basis for diagnosing which component requires adjustment. 
This iterative dimension makes it particularly appropriate for courses in rapidly evolving fields such as SSD, where both content and pedagogical approaches must continuously adapt to emerging threats and industry practices.

\subsection{Experiential Learning Activities in Computing Education}
Experiential learning, broadly defined as learning through doing and reflecting on experience~\cite{kolb2014experiential}, has been widely recognized as an effective pedagogy in computing and Software Engineering (SE) education. Unlike passive instructional approaches, it engages students in authentic tasks that mirror real-world professional practice, thereby developing both technical competence and skills.

In computing education, experiential learning activities take several forms~\cite{kolb2014experiential}. Tool-based labs provide hands-on engagement with industry-standard tools, allowing students to apply theoretical concepts in realistic scenarios~\cite{chatley2017lean}. Case studies offer structured opportunities to analyze and solve real-world problems in a controlled learning context~\cite{hilburn2007case}. Research-oriented  work engages students in investigating and evaluating emerging tools and techniques, extending learning beyond the established curriculum~\cite{nowostawski2018gamifying}. Project-based learning, commonly adopted in SE education to foster soft skills, engages students in sustained, collaborative development tasks ~\cite{sedelmaier2018practicing} that integrate multiple course concepts across a semester. 

The effectiveness of experiential learning activities depends critically on how well they support the achievement of specific learning outcomes. Without explicit alignment between activities and outcomes, experiential learning risks becoming disconnected from the theoretical foundations it is intended to reinforce \cite{biggs2011teaching}. 

Taken together, these three areas, SSD, constructive alignment, and experiential learning, form the conceptual foundation for this study.

\section{Related Work}\label{related}

In the following, we elaborate on the literature review in terms of SSD in undergraduate education, and Experiential Learning Activities in Computing Education.

\subsection{Secure Software Development in Undergraduate Education}

Many educational institutions have taken significant steps to integrate SSD concepts into their curricula. Boston University's MS in Software Development highlights the importance of delivering secure, reliable software~\cite{bostonuniv2025msssd}, Radford University's Center for Information Security demonstrates a dedicated focus on security education~\cite{radforduniv2025cis}, and the University of South Australia integrates security foundations into its SE curriculum~\cite{unisa2025securityfoundations}. These programs typically combine theoretical frameworks with practical components such as hands-on labs, real-world case studies, and project-based learning.

Several studies have proposed structured approaches to teaching SSD.~\citet{10.1145/1231047.1231052} developed a comprehensive course consisting of ten modules as a capstone for a graduate certificate in secure SE, using a semester-long web development project as the central learning activity.~\citet{mcmanus2018security} presents a Security by Design approach for IoT systems, incorporating formal modeling and secure development practices into a three-course sequence.~\citet{10.1145/1536274.1536308} proposed a senior-level course emphasizing secure coding standards, design methodologies, and risk assessment, prioritizing security in the design phase.~\citet{yuan2016secure} offer a synthesis of existing frameworks and pedagogical resources for SSE education, identifying three common approaches i.e., dedicated courses, integration throughout existing courses, and full degree programs.~\citet{8659217} utilized authentic problem-based learning to teach secure programming, demonstrating improved student comprehension and skill retention.

While these contributions advance SSD education, none explicitly applies a curriculum design framework to evaluate and iteratively refine the alignment between learning outcomes, teaching activities, and assessments across multiple semesters.

\subsection{Experiential Learning Activities in Computing Education}

Prior work has examined a range of experiential learning activities in computing education, including tool-based labs ~\cite{chatley2017lean}, case studies~\cite{hilburn2007case}, research-oriented activities ~\cite{nowostawski2018gamifying}, and project-based learning ~\cite{sedelmaier2018practicing}. However, these activities have largely been studied individually rather than within a curriculum design framework that explicitly aligns them with learning outcomes. 

Constructive alignment has been successfully applied in computing and SE education~\cite{cain2016reflections, linhuber2023constructive}, making it a suitable foundation for designing computing curricula.

Based on the reviewed literature, two distinct bodies of work have been identified that have not been brought together. 
On the one hand, SSD education research documents various course designs and pedagogical approaches but lacks a principled curriculum design framework for evaluating and refining alignment between learning outcomes, activities, and assessments, underscoring the importance of applying a design framework such as constructive alignment when integrating experiential activities into a course. On the other hand, constructive alignment has not been applied to SSD education specifically, nor used as a lens for iterative course refinement across multiple semesters.

To bridge the above gaps, we apply constructive alignment both as a design framework and an analytical lens for structured reflection, examining how four types of experiential learning activities were iteratively refined across three semesters to strengthen the connection between SSD theory and practice. 

Further, our work differs from prior SSD courses in three specific ways: i) unlike~\citet{10.1145/1231047.1231052}, which targets graduate certificate students, our course is designed specifically for undergraduates; ii) unlike~\citet{10.1145/1536274.1536308}, which focuses on the design phase, we integrate security across the full SDLC; and iii) unlike~\citet{yuan2016secure}, which synthesizes frameworks without reporting on a live course, we present three semesters of iterative delivery using a principled analytical framework.
Accordingly, in this work, constructive alignment provides the pedagogical framework used to design, deliver, and iteratively refine the secure software development course.

\section{Research Methodology}\label{methodology}

\subsection{Research Design}

This study adopts a retrospective qualitative case study design~\cite{yin2018case} to investigate the iterative design and refinement of experiential learning activities in a standalone undergraduate SSD course over three semesters. The case study approach is appropriate because it facilitates an in-depth examination of how constructive alignment informed curriculum evolution within a real educational setting. It also captures the complex interactions among student performance, instructor reflection, and continuous refinement of course materials, which are integral to understanding the phenomenon.

Structured reflection serves as the primary analytical method in this study. Rather than reporting reflections informally, we analyze each experiential learning activity using a consistent analytical framework. The framework is applied across four activity types: tool-based labs, case studies, research activities, and projects. Each activity is evaluated along four dimensions of constructive alignment: (1) the intended CLOs addressed, (2) the implementation challenges encountered, (3) the refinement decisions made in response, and (4) evidence of improved alignment in subsequent semesters. This structured approach transforms practitioner reflection into a systematic qualitative method for evaluating curriculum alignment and informing continuous course improvement~\cite{schn1983reflective}.

\subsection{Course Context}

The SSD course is taught at [institution anonymized] as part of the undergraduate program in SE (SE and cybersecurity track). It is taken by students in the third or final year of the Bachelor of SE, Bachelor of Computer Science, and Bachelor of Information Systems programs. The only prerequisite is a course on Fundamentals of Cybersecurity.
A single-course design was chosen in this work to allow sustained tracking of alignment evolution across three semesters, rather than a cross-sectional comparison across institutions.

The course runs for 15 weeks per semester, with weeks 16--17 dedicated to final examinations. It was delivered across three semesters, with approximately 22-25 students per section. Assessment data covering three sections across three semesters (24, 19, and 22 students in Sections 1, 2, and 3 respectively) is reported in Section~\ref{assessment}.

The course is structured around six CLOs that serve as the alignment anchor for all activities and assessments:

\begin{itemize}
    \item \textbf{CLO1:} Identify the most common security threats, risks, and attack vectors for software systems.
    \item \textbf{CLO2:} Develop specifications for a software system that fully specify functional and non-functional security requirements.
    \item \textbf{CLO3:} Apply the concepts of threat modeling, secure design principles, and software security principles on a software development project.
    \item \textbf{CLO4:} Analyze software development best practices for minimizing vulnerabilities in the construction phase.
    \item \textbf{CLO5:} Conduct security verification and assessment of a software application.
    \item \textbf{CLO6:} Create a mid-sized secure software system within a group.
\end{itemize}

\subsection{Data Sources}

The study draws on four data sources:

\textbf{Course design documentation}: records of activity design decisions, tool selections, case study choices, and project structures across three semesters, including the rationale for changes made between semesters.

\textbf{Assessment results}: grade distributions across assessment components including midterm examinations, quizzes, assignments, projects, and final examinations, reported across three semesters in Table~\ref{tab:ssd_results}.

\textbf{Student feedback}: responses to a seven-question survey administered at the end of each semester, using a five-point Likert scale to evaluate student satisfaction with course objectives, workload, learning resources, and overall quality (see Table~\ref{students_feedback}).

\textbf{Instructor reflections}: structured reflective observations recorded by the course instructors at the end of each semester, capturing observed challenges in CLO-activity alignment and the decisions made in response.

\subsection{Analytical Approach}

Data were analyzed through a structured reflection framework applied consistently across the four experiential activity types. For each activity type, we examined:

\begin{enumerate}
    \item \textbf{Initial design and CLO alignment} — what activity was designed, which CLOs it was intended to achieve, and how it was expected to bridge theory and practice.
    \item \textbf{Challenges encountered} — what difficulties were observed through student performance, feedback, or instructor observation that indicated misalignment between the activity and its intended CLO achievement.
    \item \textbf{Reflective refinement decisions} — what refinements were made in response, grounded in constructive alignment principles.
    \item \textbf{Evidence of improved alignment} — what subsequent assessment trends or feedback patterns indicated that the refinement strengthened CLO achievement.
\end{enumerate}

This analytical structure is applied uniformly across Sections~\ref{findings} to enable cross-activity comparison and the derivation of transferable design principles in Section~\ref{discussion}.

\section{Course Design Under Constructive Alignment}\label{cdesign}

\begin{figure}[ht]
  \centering
  \includegraphics[scale=0.25]{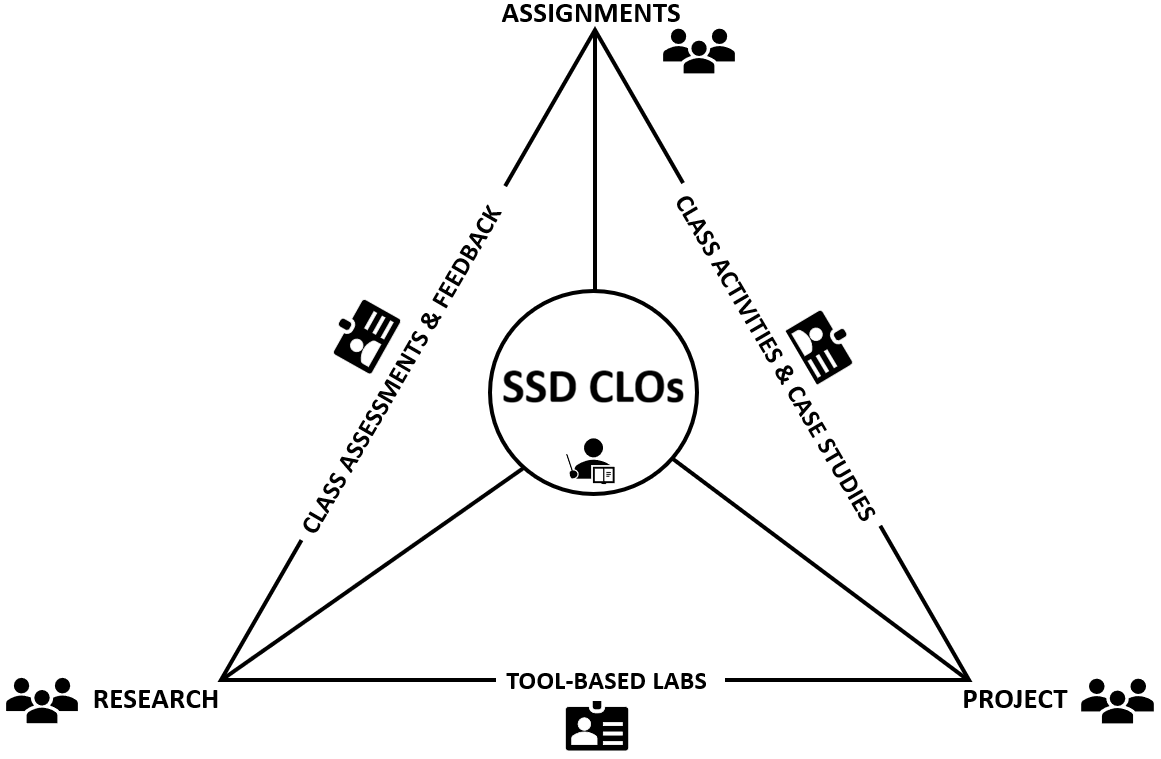}
  \caption{SSD Learning Framework: SSD concepts (inside circle) and four experiential activity types mapped to CLOs.}
  \label{fig:framework}
\end{figure}

\subsection{CLOs as the Alignment Anchor}

Constructive alignment begins with clearly articulated intended learning outcomes that express what students should be able to do by the end of the course~\cite{biggs2011teaching}. In the SSD course, six CLOs serve this anchoring function (see Section~\ref{methodology}), spanning the full SDLC from threat identification through secure implementation and group-based system development.

\subsection{Lecture Content Mapped to CLOs}

Lectures provide the theoretical foundation that experiential activities are designed to demonstrate. The course follows a structured 15-week cumulative progression, detailed in Table~\ref{tab:cysX_weeks}, where covered topics build on previous ones to cover the full secure SDLC. Week~\#1 begins with foundational security principles including the CIA triad~\cite{whitman2009principles}, attack surfaces,\footnote{While there is no conventional definition of attack surfaces, they cover any ways in which an adversary can enter a system and potentially cause damage~\cite{theisen2018attack}.} zones of trust,\footnote{Zone of trust is a region of the Internet where people follow common rules to keep shared resources secure~\cite{clark2021trust}.} and common misconceptions in SSD, addressing CLO1. The course then moves through secure requirements engineering (Weeks 3--5, CLO2), security architecture and design including threat modeling~\cite{scandariato2015descriptive} and secure design principles~\cite{ebad2022exploring} (Weeks 6--8, CLO3), secure coding and the OWASP Top 10 (Weeks 9--11, CLO4), security testing and secure deployment and DevSecOps models including SAST~\cite{shen2023empirical} and DAST~\cite{peterson2020dynamic} (Weeks 12--14, CLO5), and advanced topics in IoT, mobile, and cloud security (Week~15, CLO1).

To ensure lecture content aligns with established professional standards, we benchmarked the curriculum against three external references: the Certified Secure Software Lifecycle Professional (CSSLP) certification~\cite{paul2013csslp}, the System Security Knowledge Area from SWEBOK v4.0~\cite{swebok2021}, and CyBOK v1.1.0~\cite{cybok2021}. This benchmarking is itself a constructive alignment exercise verifying that CLOs reflect current professional expectations before activities are designed to operationalize them. The comparison identified gaps subsequently addressed through lecture revision, most notably the addition of deployment management content (Week~14).
This gap suggests that deployment management content may be systematically underrepresented in academic SSD curricula relative to industry certification standards, an observation with implications beyond this course.

\begin{table}[h]
\caption{SSD Weekly Topics and CLO Mapping}
\label{tab:cysX_weeks}
\centering
\begin{tabular}{p{1cm} p{11cm} p{.8cm}}
\textbf{Week} & \textbf{Key Topics Covered (After refinements)} & \textbf{CLO} \\
\midrule
1--2 & Introduction to Security: CIA Triad, Security Perimeter, Zones of Trust, Attack Surface, Misconceptions in SSD, Secure SDLC Phases and Practices & CLO1 \\

3--5 & Secure Requirements Engineering: Functional vs. Non-functional Security Requirements, SQUARE, CORAS, Misuse/Abuse Cases & CLO2 \\

6--8 & Security Architecture \& Design: Threat Modeling, Attack Trees, Secure Architecture \& Design Review, Secure Design Principles, Secure Design Guidelines, Secure Design Patterns, Third-Party Risks & CLO3 \\

9--11 & Secure Coding: Top 10 Secure Coding Practices, Secure Coding Standards \& Principles, OWASP Top 10, Defensive Coding, Code-Level Attacks (e.g., SQL Injection, XSS, CSRF), Authentication and Authorization & CLO4 \\

12--13 & Security Testing: Risk-Based Testing, Code Review, Penetration Testing, Continuous Integration Testing, Fuzz Testing, SAST, DAST & CLO5 \\

14 & Secure Deployment \& Development Models: Deployment Management, Patch Management, Change Control, Monitoring \& Logging, Incident Response Cycle, DevOps, DevSecOps, OpenSAMM, BSIMM & CLO5 \\

15 & Advanced Topics: IoT Security, Mobile Security (BYOD, OWASP Mobile Top 10), Cloud Security (IAM, Tokenization), Usable Security & CLO1 \\

16--17 & \textbf{Final Exams} & -- \\
\end{tabular}
\end{table}

\subsection{Experiential Activity Types and CLO Alignment Intent}

To achieve the CLOs established above, the course integrates four types of experiential learning activities, forming the Teaching and Learning Activities (TLAs) component of the constructive alignment framework (see Figure~\ref{fig:framework}). Table~\ref{tab:clo_activity_map} presents the mapping between each activity type, its primary CLOs, and its theory \& practice bridge role.

\begin{table}[h]
\caption{Activity Types, Primary CLOs, and Theory\& Practice Bridge Role}
\label{tab:clo_activity_map}
\centering
\begin{tabular}{p{2.5cm} p{3cm} p{7cm}}
\textbf{Activity Type} & \textbf{Primary CLOs} & \textbf{Theory--Practice Bridge} \\
\midrule
Tool-based Labs & CLO2, CLO3, CLO4, CLO5 & Hands-on secure SDLC tool application \\
Case Studies & CLO2, CLO3 & Methodology application in realistic scenarios \\
Research Activities & CLO1, CLO2, CLO3, CLO4, CLO5 & Current threat landscape awareness and emerging topics in secure SDLC\\
Projects & CLO6 & Full SDLC integration on real software \\
\end{tabular}
\end{table}

\textbf{Tool-based labs} engage students individually in hands-on application of industry-standard security tools across SDLC phases, achieving CLO2, CLO3, CLO4, and CLO5 through authentic security tasks such as writing security requirements, threat modeling, static code analysis, and secure deployment.

\textbf{Case studies} introduce students to structured SSD methodologies through realistic scenarios, primarily reinforcing CLO2 and CLO3 by requiring application of formal methods i.e.,  SQUARE~\cite{Mead2005_SQUARE}, CORAS~\cite{lund2010model}, and Misuse/Abuse Cases~\cite{alexander2003misuse} without the full complexity of live development.

\textbf{Research activities} develop students' capacity to critically engage with emerging developments in SSD, covering all CLOs through exposure to current threat landscapes and emerging application domains, through both individual and group inquiry activities.

\textbf{Projects} are the most comprehensive learning activity in the course. They primarily assess CLO6 while also reinforcing CLO2--CLO5 through five structured phases that mirror the SDLC: selection and analysis (P1), requirements engineering (P2), architecture and threat modeling (P3), secure implementation and testing (P4), with a detailed report, presentation, and structured inter-team peer review (P5).

\subsection{Assessment Tasks and CLO Verification}

The third component of constructive alignment is the assessment structure through which CLO achievement is verified. Table~\ref{tab:assessment} presents the assessment components, comprising midterm and final examinations, quizzes, assignments and activities, project and presentation, and attendance and participation. This distributed structure ensures all six CLOs are verifiable through appropriate assessment tasks which is a requirement of constructive alignment ensuring that assessment can detect the behaviors specified in the outcomes~\cite{biggs2011teaching}.

Table~\ref{tab:clo_assessment_map} summarizes the full alignment between CLOs, activity types, and assessment components, providing the foundation for the reflection cycles reported in Section~\ref{findings}.

\begin{table}[h]
\caption{CLO, Activity, and Assessment Alignment Map}
\label{tab:clo_assessment_map}
\centering
\begin{tabular}{p{1cm} p{5.5cm} p{6.2cm}}
\textbf{CLO} & \textbf{Activities/Deliverables} & \textbf{Assessed Through} \\
\midrule
CLO1 & Lectures, Research, Labs & Assignments, Quizzes, Midterm \& Final Exam \\
CLO2 & Lectures, Case Studies & Quizzes, Assignments, Midterm \& Final Exam \\
CLO3 & Lectures, Labs, Case Studies & Quizzes, Assignments, Midterm \& Final Exam \\
CLO4 & Lectures, Research, Labs & Quizzes, Assignments, Final Exam \\
CLO5 & Lectures, Labs & Assignments, Final Exam \\
CLO6 & Five Project Phases & Project, Presentation, Peer Team Review \\
\end{tabular}
\end{table}

\section{Findings: Four Reflection Cycles}\label{findings}

The following four reflection cycles examine how each experiential activity type was iteratively refined across three semesters to strengthen constructive alignment between CLOs, teaching activities, and assessment outcomes. Each cycle applies the same analytical structure i.e., initial design intent, challenges encountered, reflective decision and change, and evidence of improved alignment, enabling cross-activity comparison and derivation of design principles in Section~\ref{discussion}. Across all four activity types, evolution occurred at two levels: structural refinements to the activities themselves, and scenario-level refinements that deepened engagement with changing trends in SSD.

\subsection{Tool-Based Labs}\label{sec:labs}

\subsubsection{Initial Design and CLO Alignment Intent}

Tool-based labs were incorporated from the first semester as the primary \textbf{hands-on learning activity for achieving the CLOs}. The design intent was to engage students in authentic, task-based work with security tools across the SDLC, supporting the achievement of CLO2 through secure requirements engineering, CLO3 through threat modeling and secure design, CLO4 through secure software development practices, and CLO5 through security verification and assessment. The initial tool set comprised three tools selected for their industry relevance: the Damn Vulnerable Web Application (DVWA)\footnote{\url{https://github.com/digininja/DVWA}} for web security testing, the Microsoft Threat Modeling Tool\footnote{\url{https://learn.microsoft.com/en-us/azure/security/develop/threat-modeling-tool}} for threat modeling, and SonarQube\footnote{\url{https://www.sonarsource.com/products/sonarqube/}} for static code analysis. Each tool was mapped to a specific SDLC phase and CLO, reflecting the initial constructive alignment intent.

\subsubsection{Challenges Encountered}

Several challenges emerged through both formal student evaluations and informal feedback, guiding iterative refinements to improve the effectiveness of the tool-based labs in achieving the intended CLOs.

\textbf{Platform incompatibility} limited participation for a significant portion of students. The Microsoft Threat Modeling Tool was restricted to Windows, excluding students using macOS or Linux from full participation and creating inequitable access to the CLO3 achievement experience.

\textbf{Complex installation processes} consumed lab time and distracted from core learning objectives. DVWA required local installation and configuration that proved error-prone across operating systems, while SonarQube's complex setup proved beyond many students' technical capacity within lab time constraints. The cognitive load of tool installation competed directly with the intended cognitive engagement with SSD concepts, effectively displacing the learning the tool was designed to support.

\textbf{Disconnect between lab tools and lecture content} reduced perceived relevance. DVWA's vulnerabilities were outdated relative to current threat landscapes, weakening alignment with CLO5, which requires students to conduct security verification against contemporary vulnerabilities. Students reported difficulty connecting tool-based tasks to the theoretical SSD concepts covered in lectures.

\textbf{Academic integrity concerns} arose due to the lack of tool personalization and traceable outputs. The absence of user-specific dashboards or completion records made it difficult to verify individual student work, resulting in instances where students submitted lab work completed by peers. This undermined both the assessment validity and the individual CLO achievement intent of the lab activities.

Collectively, these challenges revealed a misalignment between the tools selected and the practical conditions required for effective CLO achievement: tools that cannot be reliably accessed, connected to lecture content, and individually verified cannot consistently activate the intended learning outcomes.

\subsubsection{Reflective Decision and Change}

Reflecting on these challenges through the constructive alignment lens, the core diagnostic was clear: the tools were conceptually appropriate for CLO achievement but practically unsuitable for the course context. The refinement decision was guided by explicit selection criteria derived from the observed challenges:

\begin{itemize}
    \item Cross-platform compatibility to ensure equitable student access
    \item Web-based deployment to eliminate local installation requirements
    \item Realistic, scenario-based environments to maintain authenticity and lecture relevance
    \item User-specific traceable outputs to support academic integrity and individual assessment
    \item Coverage across all SDLC phases to maintain full CLO mapping
\end{itemize}

Applying these criteria, the original tool set was replaced with five cross-platform, browser-based tools covering the full SDLC (see Table~\ref{tab:tool_evolution}): ReqView\footnote{\url{https://www.reqview.com}} for security requirements elicitation (CLO2, Activity~2), OWASP Threat Dragon\footnote{\url{https://owasp.org/www-project-threat-dragon/}} for STRIDE-based threat modeling (CLO3, Activity~7), CORAS for structured risk analysis (CLO3, Activity~5), PortSwigger\footnote{\url{https://portswigger.net}} for web application security testing including SQL injection, XSS, CSRF, and access control (CLO5, Activity~9), and SonarCloud\footnote{\url{https://www.sonarsource.com}} for cloud-based static code analysis (CLO4, Activity~10). For secure deployment, Play With Docker was initially introduced but subsequently replaced by a dedicated Render-based deployment activity (Activity~11), in which students deploy a pre-built web application on Render\footnote{\url{https://render.com/}} using GitHub, applying secure deployment practices including environment variables, avoiding hardcoded secrets, and verifying HTTPS, reflecting more current, industry-relevant cloud deployment practices (CLO4).

\begin{table}[h]
\caption{Tool Evolution Across Course Iterations}
\label{tab:tool_evolution}
\centering
\begin{tabular}{p{4cm} p{3cm} p{2.5cm} p{3.5cm}}
\textbf{Tool} & \textbf{SDLC Phase} & \textbf{CLO} & \textbf{Replaces/Introduces} \\
\midrule
ReqView & Requirements & CLO2 & — \\
CORAS & Risk Analysis & CLO2 & — \\
OWASP Threat Dragon & Threat Modeling & CLO3 & MS Tool \\
PortSwigger & Secure Coding & CLO4 & DVWA \\
SonarCloud & Security Testing & CLO5 & SonarQube \\
Render + GitHub & Secure Deployment & CLO5 & —  \\
\end{tabular}
\end{table}

Beyond the tool replacement, the labs continued to evolve at the \textbf{scenario level} to reflect changing trends in SSD. While Activity~7 introduced OWASP Threat Dragon through a guided online banking threat modeling scenario, Activity~13 extended the same tool to a more complex, research-paper-driven smart home IoT scenario~\cite{anwar2020modeling}, requiring students to independently build a STRIDE-based threat model for IoT sensing devices, communication channels, APIs, and databases. This scenario evolution reflects the growing prominence of IoT security in the threat landscape and demonstrates how tool-based labs can track emerging trends without requiring additional tool introductions.

\subsubsection{Evidence of Improved Alignment}

Following the tool replacement, lab completion rates improved as setup barriers were eliminated, enabling students to focus on the intended SSD tasks rather than tool configuration. Assignment and activity scores showed the most consistent and substantial improvement across semesters (10.64 $\rightarrow$ 13.91 $\rightarrow$ 14.34 out of 15, see Table~\ref{tab:ssd_results}), directly reflecting stronger CLO achievement across the full SDLC.

A dedicated lab evaluation survey administered across two sections (n=22 per section) provided direct evidence of improved alignment following the tool redesign. Across both sections, 63.6\% of students strongly agreed that the digital tools made lab sessions more accessible, inclusive, and flexible, and between 68.2\% and 72.7\% strongly agreed that the tools enhanced their overall learning experience. Students specifically highlighted the interactivity of PortSwigger, the visual modeling features of OWASP Threat Dragon and CORAS, and the ease of use of ReqView as most impactful. The traceability of tool outputs particularly SonarCloud and PortSwigger's user-specific dashboards also addressed the academic integrity challenge, with each student generating unique, verifiable lab artifacts.

The replacement tools also provided more comprehensive SDLC coverage extending CLO  achievement from three CLOs to five  and the scenario evolution of Activity~13 further strengthened CLO3 achievement by engaging students with contemporary IoT security challenges rather than generic examples.

\begin{summarybox}{Reflection: Tool-Based Labs}
Tools that match the intended CLOs are not always effective if they are difficult to use, disconnected from the course content, or unable to provide clear evidence of student learning. To address these issues, new tools were introduced based on practical criteria such as cross-platform compatibility, web-based access, realistic security scenarios, support for different SDLC phases, and the ability to track individual student work. This resulted in a tool set that better aligned with the course objectives while also supporting academic integrity. In addition, updating the scenarios used within existing tools such as (Activity~13) showed that lab activities can be adapted to reflect emerging security threats without the need to continually replace the tools themselves.
\end{summarybox}

\subsection{Case Studies}\label{sec:casestudies}

\subsubsection{Initial Design and CLO Alignment Intent}

Case studies were integrated to achieve CLO2 and CLO3 by engaging students in the application of formal SSD methodologies such as SQUARE~\cite{Mead2005_SQUARE}, CORAS, and Misuse/Abuse Cases to realistic software scenarios. The design intent was to provide a structured middle ground between abstract theoretical instruction and the full complexity of project-based development, allowing students to practice applying methodology in a controlled context before encountering it in the project phases.

Three methodologies were each addressed through a dedicated case study. Initially, the Air Traffic Management (ATM) Arrival Management component~\cite{lund2011risk} was used to teach CORAS risk analysis. The Asset Management System (AMS)~\cite{Mead2005_SQUARE} was used to teach the full nine-step SQUARE methodology. Misuse/Abuse Cases~\cite{alexander2003misuse} were introduced through a web portal security scenario and an online shopping platform scenario.

\subsubsection{Challenges Encountered}

The ATM case study for CORAS proved ineffective for several interconnected reasons: the domain was complex and unfamiliar to students, making it difficult to engage meaningfully with risk analysis when cognitive resources were consumed by domain understanding. The case study contained excessive technical detail creating information overload, many threats were too abstract to visualize concretely, and the absence of tool support reduced engagement, as students constructed CORAS diagrams manually without scaffolding.

The AMS case study for SQUARE presented a similar challenge. The full nine-step SQUARE methodology applied to a large domain-specific system produced more information than students could meaningfully process within available time, with many reporting feeling overwhelmed by case study volume rather than engaging with the methodology itself.

A consistent misalignment pattern emerged: case studies that were methodologically appropriate for CLO2 and CLO3 were practically misaligned with students' cognitive capacity and domain familiarity, displacing rather than achieving the intended learning.

\subsubsection{Reflective Decision and Change}

The reflective analysis identified two recurring challenges: limited domain knowledge and information overload. Course refinements were designed to address both issues while ensuring that learning activities remained aligned with the intended CLOs and supported students in demonstrating the expected learning outcomes.

For \textbf{CORAS}, the the Air Traffic Management (ATM) case study was replaced with more relatable practical scenarios~\cite{lund2011guided} drawn from domains familiar to students. Two scenarios were introduced: a healthcare system targeted by cybercriminals (deliberate human threats i.e., hackers exploiting insufficient security mechanisms to access patient health records), and a telehealth system experiencing network instability (non-human threats i.e., system and network failures compromising patient data integrity). Tool support was introduced through the CORAS modeling tool~\cite{CorasTool}, enabling students to create traceable diagrams linking threats $\rightarrow$ vulnerabilities $\rightarrow$ risks $\rightarrow$ countermeasures, making relationships concrete and visible.

For \textbf{SQUARE}, the full Asset Management System (AMS) case study was retained as an optional reference resource but removed from the core instructional sequence. Instead, the SQUARE-Lite case study based on the VADSoft Project~\cite{Mead2012_SQUARELite} was adopted as the primary teaching case. SQUARE-Lite distils the nine-step methodology into four core steps i.e, agreeing on definitions, identifying security goals, eliciting security requirements, and prioritizing requirements within a manageable project context, allowing students to engage with security requirements engineering essentials without domain-specific complexity overwhelming the methodological learning.

For \textbf{Misuse/abuse cases}, existing scenarios were retained but enriched with structured collaborative activities such as whiteboard diagramming, peer discussion, and error-correction exercises where students identified and corrected intentional mistakes in provided diagrams increasing active engagement with the methodology.

\subsubsection{Evidence of Improved Alignment}

Following case study refinements, the CORAS tool produced clearer, more complete student risk analysis outputs, with traceable threat diagrams consistently appearing in student submissions. Adoption of SQUARE-Lite resulted in more consistent student completion of all methodology steps, with fewer instances of students abandoning the process due to domain complexity. Midterm scores, which assess CLO2 and CLO3 theoretical understanding, showed consistent improvement across semesters (13.91 $\rightarrow$ 14.18 $\rightarrow$ 16.85 out of 20), reflecting stronger methodology comprehension following case study simplification. Student feedback identified CORAS as particularly effective specifically noting its visual, structured approach as making risk relationships clear and easy to understand.

\begin{summarybox}{Reflection: Case Studies}
Lack of domain knowledge and information overload are common challenges when students work with complex real-world case studies that are outside their experience. Using simpler and more relatable scenarios, together with appropriate tool support, helped students engage more effectively with the methodology. The evolution of SQUARE-Lite showed that case studies do not need to include every methodological detail to achieve the intended CLOs. Once students understood the core concepts through simplified case studies, they were able to apply the complete methodology successfully in their projects.
\end{summarybox}

\subsection{Research Activities}\label{sec:research}

\subsubsection{Initial Design and CLO Alignment Intent}

Research activities were initially introduced to achieve CLO1 i.e., identifying security threats, risks, and attack vectors  while building awareness of how SSD principles apply across emerging application domains. The design intent was twofold: group research tasks would expose students to recent developments in SSD across domains such as IoT, mobile, and cloud computing, while individual research tasks would develop independent analytical skills in understanding and classifying code-level vulnerabilities. Both components were included from early semesters to develop collaborative and independent research competencies.

\subsubsection{Challenges Encountered}

The primary challenge with group research tasks was maintaining their relevance across semesters. SSD is a rapidly evolving field, and research topics selected in one semester can quickly become outdated. As a result, activities may no longer align well with CLO1, which requires students to identify \emph{current} threats and attack vectors, rather than historical or less relevant ones.

For individual research tasks, a secondary challenge emerged in achieving sufficient analytical depth. Students were initially able to describe code-level attacks at a surface level but struggled to classify them accurately using established standards such as CWE and OWASP, and to illustrate vulnerabilities through concrete code examples. This indicated that the task design did not provide enough scaffolding to support the analytical skills required by CLO1 beyond basic description.

\subsubsection{Reflective Decision and Change}

To address the challenge of keeping research topics up to date, group research topics were revised each semester to reflect the latest developments in SSD. Topics evolved to include metaverse applications, quantum computing security, and, most recently, AI integration in secure software development, ensuring that the activity consistently supported CLO1 by focusing on the current threat landscape rather than historical issues.

For individual research tasks, the task structure also evolved through refinement. In (Activity\~8), the task was restructured to focus specifically on injection attacks. Students were required to select two attack types from a pool of 19 injection categories, including Lightweight Directory Access Protocol (LDAP) injection, XPath injection, Server-Side Template Injection, and NoSQL injection. For each attack, they had to provide a detailed description, include a code snippet illustrating the vulnerability in an e-banking or e-commerce context, and analyze its real-world impact. In later iterations, additional attack categories were introduced to provide greater diversity and expose students to a broader range of code-level attacks.

The most recent evolution (Activity~12) introduced an individual academic poster on AI integration in secure software development, requiring students to select one SDLC phase, identify an AI tool used in practice to improve security in that phase (such as GitHub Copilot, AI-based SAST/DAST tools, or AI-assisted threat modeling), demonstrate its use through a concrete example, and explain how it improves security. This evolution reflects the growing prominence of AI in SSD practice and ensures CLO1 achievement remains aligned with the current state of the field.

\subsubsection{Evidence of Improved Alignment}
The semester-by-semester revision of group research topics ensured that the activities remained aligned with the current SSD landscape and consistently supported CLO1. Student presentations demonstrated increasing sophistication in connecting domain-specific threats to core SSD principles. The structured injection attack task (Activity~8) produced more analytically rigorous individual outputs, with students demonstrating accurate attack classification and concrete code-level vulnerability illustrations. Quiz scores, which most directly reflect CLO1 achievement, showed an overall upward trend across semesters (6.63 $\rightarrow$ 8.38 $\rightarrow$ 8.06), with the slight Semester~3 variation attributable to quiz content adjustments rather than a decline in CLO1 achievement.

\begin{summarybox}{Reflection: Research Activities}
Research activities must evolve with the field they study. Semester-by-semester revision of group topics, progressive scaffolding of individual tasks from description to classification, and the introduction of AI integration as the latest evolution demonstrate that research activities can \textbf{provide a continuously updated approach to achieving CLOs}. The evolution from injection attack analysis to the AI integration poster and advanced topics in secure SDLC reflects a deliberate progression from understanding established threats to examining how emerging technologies are reshaping the threat landscape and secure SDLC.
\end{summarybox}

\subsection{Projects}\label{sec:projects}

\subsubsection{Initial Design and CLO Alignment Intent}

The course project was designed as the most comprehensive learning component in the course, directly addressing CLO6 while reinforcing CLO2--CLO5 across five structured phases. Its purpose was to provide a sustained, authentic development experience that integrated prior learning into a coherent real-world application. The five-phase structure i.e., selection and analysis (P1), requirements engineering (P2), architecture and threat modeling (P3), secure implementation (P4), and report and presentation (P5) mirrored the SDLC phases covered in the lectures, creating direct alignment between theoretical instruction and project practice. Teams of three to four students selected open-source applications from diverse domains, including learning management systems (e.g., Chamilo, Moodle, Canvas), browsers (e.g., Dooble, OnionBrowser), multimedia tools (e.g., OBS Studio), e-commerce systems (e.g., Bagisto), and healthcare platforms (e.g., OpenClinica).

\subsubsection{Challenges Encountered}

Three challenges emerged in early project delivery that indicated misalignment between project design and CLO6 achievement.

\textbf{Tool integration.} Students initially treated labs and projects as separate activities, failing to carry tool-based skills from lab contexts into project phases where they were relevant. Project specifications in early semesters described what students should produce in each phase but did not explicitly require the use of specific tools, leaving tool application to student discretion. This weakened the cumulative constructive alignment design in which labs were intended to prepare students for tool application in projects.

\textbf{Uneven intra-team contribution.} Some team members engaged deeply with specific phases, while others remained peripheral, undermining the intent of CLO6 that all students develop the ability to contribute effectively to secure software development within a team. The absence of structured accountability mechanisms allowed uneven contributions to persist across the project phases.

\textbf{Limited inter-team peer review.} Inter-team peer review was limited to the presentation stage, where teams could ask questions during or after the P5 presentations. While this encouraged some cross-team engagement, the format was inherently constrained. Questions were time-pressured, spontaneous, and disconnected from the written reports, limiting students' ability to critically evaluate the SSD decisions documented throughout the project. As a result, inter-team feedback rarely went beyond surface-level observations, reducing its value as a learning activity.

\subsubsection{Reflective Decision and Change}

Four structural refinements addressed the observed challenges, each representing a deliberate constructive alignment intervention.

\textbf{Project specification refinement.} Project specifications were revised to  incorporate specific tools in different project phases. Students used ReqView in P2 to document security requirements, OWASP Threat Dragon in P3 for threat modeling, and SonarCloud in P4 for static code analysis.

This change created a clear link between the skills learned in labs reinforcing their application in the project. 

To verify tool usage, students had to submit tool-generated artifacts as part of their project deliverables. These included requirements documents, threat models, and static analysis reports. This made tool integration a visible and assessable part of the project.

\textbf{Intra-team peer review} was introduced as a mandatory component, requiring all members to evaluate each other's contributions to each project phase. This created an accountability mechanism encouraging consistent engagement across the team and across all phases, directly supporting CLO6 for all students rather than only the most active contributors.

\textbf{Inter-team peer reviews} were introduced using~\citet{perusall2025}, a social annotation platform that allowed teams to review and comment on each other's final project reports. Instead of relying only on questions during presentations, students reviewed reports directly and added comments, questions, and feedback at specific locations in the document.

To encourage more meaningful reviews, students were asked to provide feedback on the final report, covering all five project phases. This approach encouraged deeper engagement with the project artifacts and gave students the opportunity to practice critical evaluation skills. It also better reflected real-world secure software development, where security decisions are often reviewed through project documentation rather than presentation discussions.

To improve the quality of peer reviews, review pairings were assigned by the instructor who matched teams based on similar application domains. For example, teams working on learning management systems (e.g., Moodle and Canvas) reviewed each other's work, while teams working on e-commerce systems (e.g., Bagisto and OpenCart) were paired together. This ensured that reviewers had enough domain knowledge to understand and evaluate security decisions effectively.

At the same time, the paired projects were sufficiently different to require genuine analysis rather than simple comparison. This also helped ensure that teams reviewed projects of similar scope and complexity, resulting in fairer and more meaningful feedback. As this refinement was introduced in the most recent semester, student feedback on its effectiveness is currently being collected as part of the ongoing course evaluation.
\begin{table}[!ht]
\caption{SSD Project Phases, Key Activities, and Tools}
\label{tab:ssd_phases}
\centering
\begin{tabular}{p{4cm} p{9cm}}
\textbf{Project Phase} & \textbf{Key Activities \& Tools used} \\
\midrule
\textbf{P1:} Selection \& Analysis &
Select open-source project; analyze the domain; identify assets, risks, and failures \\

\textbf{P2:} Requirements Engineering &
Apply SQUARE-Lite; identify assets; model threats (STRIDE, CIA); elicit requirements using \textbf{ReqView} \\

\textbf{P3:} Architecture \& Threat Modeling &
Define the architecture; identify trust boundaries; create threat models using \textbf{OWASP Threat Dragon} \\

\textbf{P4:} Secure Implementation &
Perform manual code review; run static analysis using \textbf{SonarCloud}; document vulnerabilities and fixes \\

\textbf{P5:} Report \& Presentation &
Present the project; revise the report based on instructor and peer feedback  using \citet{perusall2025}\\
\end{tabular}
\end{table}
The complete project structure, including the key activities and required tools for each phase, is summarized in Table~\ref{tab:ssd_phases}.

\subsubsection{Evidence of Improved Alignment}

After these revisions, project submissions included tool-generated artifacts in their project. These included threat models created using OWASP Threat Dragon, static analysis reports from SonarCloud, and security requirements documents produced using ReqView. Project and presentation scores remained consistently high across semesters, increasing slightly from 9.37 to 9.39 and then to 9.67 out of 10. These results indicate strong and sustained achievement of CLO6.

The introduction of structured peer review criteria also improved the quality of inter-team feedback. Questions and comments during project presentations became more focused and technically detailed. Students frequently identified project and lab activities as the most valuable parts of the course, particularly appreciating the phased project structure and the integration of lab tools into project work.

The Perusall-based peer review activity was introduced in the current semester. Feedback on its effectiveness is currently being collected and will be used to guide future improvements.

\begin{summarybox}{Reflection: Projects}
Projects alone do not automatically help students achieve collaborative learning outcomes. Several refinements were needed to make project activities more effective. The most important change was requiring students to use specific lab tools during different project phases. This created a clear connection between what students learned in labs and how they applied that knowledge in their projects. Additional improvements included intra-team peer reviews, inter-team peer reviews. Each of these addressed a different challenge, such as uneven team participation, limited feedback during presentations, and lack of detailed engagement with project reports. 
Review pairings were also assigned by the instructor based on project domain and complexity. This helped ensure that teams could provide meaningful and informed feedback to one another. Overall, these refinements show that project activities need careful planning and structure, just like other learning activities. Project specifications can play an important role in connecting different course activities and supporting the achievement of intended learning outcomes.
\end{summarybox}

\section{Assessment Outcomes as Alignment Evidence}\label{assessment}

Constructive alignment requires not only that learning outcomes, activities, and assessments be coherently designed, but that assessment results serve as evidence of whether that alignment produces the intended learning~\cite{biggs2011teaching}. In this section we present assessment outcome data as evidence of improving CLO achievement, interpreted through the constructive alignment lens established in Section~\ref{cdesign} and the reflection cycles reported in Section~\ref{findings}.

\subsection{Assessment Structure and CLO Verification}

The assessment structure evaluates student learning through multiple complementary components, as shown in Table~\ref{tab:assessment}. Each component targets specific CLOs and assesses a different dimension of learning: theoretical knowledge through examinations and quizzes, practical application through assignments and lab activities, collaborative development through the course project, and sustained engagement through attendance and participation.

This multi-component assessment structure is itself a constructive alignment decision. A single high-stakes examination would assess only theoretical knowledge, failing to capture the practical and collaborative dimensions of the CLOs developed through experiential learning activities. The distributed assessment structure ensures that all six CLOs are evaluated through appropriate assessment tasks~\cite{biggs2011teaching}.

Graded lab activities are evaluated on four criteria, each contributing 0.25 points for a total of 1 point per activity: (1)~\textbf{Completion}: all required steps and components fully addressed; (2)~\textbf{Accuracy}: correct use of the tool and relevance of results to task objectives; (3)~\textbf{Clarity of Submission}: screenshots or outputs are clear, properly labeled, and interpretable; (4)~\textbf{Application of Concepts}: appropriate and effective tool use demonstrating understanding of core SSD concepts. Together, these criteria ensure that students are not merely completing tasks but are applying SSD concepts correctly, consistent with the principles of constructive alignment.

\begin{table}[H]
\caption{Assessment Components for the SSD Course}
\label{tab:assessment}
\centering
\begin{tabular}{p{0.5cm} p{5cm} p{3cm} p{2cm}}
\textbf{No.} & \textbf{Assessment Components} & \textbf{Week Due} & \textbf{Weightage \%} \\

1 & Midterm & Week 6 & 20\% \\
2 & Quiz & Weeks 5, 10, 13 & 10\% \\
3 & Assignments / Activities & Weeks 1--15 & 15\% \\
4 & Project \& Presentation & Weeks 14--15 & 10\% \\
5 & Attendance \& Class Participation & Weeks 1--15 & 5\% \\
6 & Final Exam & Weeks 16--17 & 40\% \\
\end{tabular}
\end{table}

\subsection{Assessment Trends Across Semesters}

Table~\ref{tab:ssd_results} presents average assessment results across three sections of approximately 22 students each, across three semesters. Results are interpreted as indicators of improving constructive alignment, reflecting the cumulative effect of the reflection cycles reported in Section~\ref{findings}.

\begin{table}[h]
\caption{SSD Course Assessment Results Across Three Semesters}
\label{tab:ssd_results}
\centering
\begin{tabular}{p{5cm} *{3}{p{2.5cm}}}
\textbf{Assessment Type} & \multicolumn{3}{c}{\textbf{Assessment (\%)}} \\
\cmidrule(lr){1-1}\cmidrule(lr){2-4}
& \textbf{Sem. 1} & \textbf{Sem. 2} & \textbf{Sem. 3} \\

Midterm & 13.91 & 14.18 & 16.85 \\
Quiz & 6.63 & 8.38 & 8.06 \\
Assignments / Activities & 10.64 & 13.91 & 14.34 \\
Project + Presentation & 9.37 & 9.39 & 9.67 \\
Attendance \& Participation & 3.73 & 4.71 & 3.86 \\
Final Exam & 27.29 & 25.87 & 28.36 \\
\end{tabular}
\end{table}

Several trends warrant specific interpretation through the constructive alignment lens.

\textbf{Assignments and Activities} showed the most consistent and substantial improvement across semesters (10.64 $\rightarrow$ 13.91 $\rightarrow$ 14.34 out of 15, a 34.8\% increase from Semester~1 to Semester~3), providing the strongest assessment evidence of improved CLO activation through experiential activities. This trend directly reflects the tool replacements, case study simplifications, research task scaffolding, and project specification refinements reported in Section~\ref{findings}.

\textbf{Midterm scores} increased consistently (13.91 $\rightarrow$ 14.18 $\rightarrow$ 16.85 out of 20, a 21.1\% increase), suggesting strengthening theoretical knowledge as lecture content was refined against professional benchmarks and case study simplifications improved methodology comprehension. This indicates improving alignment between theoretical instruction and CLO1--CLO5 knowledge dimensions.

\textbf{Quiz scores} showed an overall upward trend (6.63 $\rightarrow$ 8.38 $\rightarrow$ 8.06 out of 10), with a slight decrease in Semester~3.

\textbf{Project and Presentation scores} remained stable with incremental growth (9.37 $\rightarrow$ 9.39 $\rightarrow$ 9.67 out of 10), consistently near ceiling, indicating strong and sustained achievement of CLO6 throughout the course, consistent with a well-structured project framework and required only incremental refinement over successive iterations.

\textbf{Final Examination scores} showed improvement overall (27.29 $\rightarrow$ 25.87 $\rightarrow$ 28.36 out of 40), with a dip in Semester~2 followed by recovery and peak performance in Semester~3, suggesting that the cumulative effect of experiential activity refinements ultimately strengthened theoretical knowledge consolidation as well as practical skills.

The most substantial improvements are concentrated in the assignment and activity components, which most directly reflect experiential learning. This supports the interpretation that the refinements made to these activities contributed to improved learning outcomes.

\subsection{Lab Tool Evaluation Survey}

A dedicated lab evaluation survey was administered across two sections (n=22 per section) to gather direct student feedback on the redesigned tool-based labs. The survey covered five tools: ReqView, CORAS, OWASP Threat Dragon, PortSwigger, and SonarCloud. Results provided both quantitative ratings and qualitative insights on tool effectiveness.

\textbf{Quantitative results.} Across both sections, 63.6\% of students strongly agreed that the digital tools made lab sessions more accessible, inclusive, and flexible. Between 68.2\% and 72.7\% strongly agreed that the tools enhanced their overall learning experience. ReqView received an average rating of 4.64 out of 5 for improving students' ability to document security requirements using digital tools.

\textbf{Tool-specific feedback.} Students identified CORAS as most aligned with course concepts, specifically noting its structured visual approach to risk analysis as making relationships between threats, vulnerabilities, and consequences clear and easy to understand. PortSwigger was highlighted for its interactivity and direct applicability to web security vulnerabilities. SonarCloud was valued for making the security review process clearer through static analysis, particularly by simplifying the setup process compared to SonarQube. ReqView was praised for ease of use. OWASP Threat Dragon's visual STRIDE-based modeling was identified as impactful for threat identification.

\textbf{Student suggestions for improvement.} Recurring themes in student suggestions included: allocating more lab time per tool to allow deeper exploration rather than broad coverage across multiple tools in a single session; providing additional guided examples,  and addressing internet connectivity issues in campus lab settings that occasionally disrupted cloud-based tool access. These suggestions directly informed ongoing refinements, including the development of more scaffolded tutorials and the consideration of reducing the number of tools covered in a single lab session in favor of deeper engagement.

\subsection{Course-Level Student Feedback}

Course-level student feedback was collected at the end of each semester through a seven-question survey (see Table~\ref{students_feedback}), using a five-point Likert scale in which each question was explicitly mapped to one or more CLOs, allowing satisfaction trends to be interpreted through the constructive alignment lens.

\begin{table}[h]
\centering
\caption{Student Feedback Survey Questions and CLO Alignment}
\label{students_feedback}
\begin{tabular}{p{3cm} p{9cm}}
\textbf{Aspect} & \textbf{Details} \\
\midrule

\textbf{Question Type} &
\begin{itemize}[leftmargin=1.6em]
    \item Closed-ended: 5-point Likert scale (1 = Strongly Disagree, 5 = Strongly Agree)
\end{itemize}
\\

\textbf{Questions} &
\begin{itemize}[leftmargin=1.6em]
    \item \textbf{Q1:} Course Objectives are achieved at the end of the term.
    \item \textbf{Q2:} I was able to achieve the CLOs.
    \item \textbf{Q3:} The actual coursework meets the Course Objectives.
    \item \textbf{Q4:} The amount of work required to achieve the Course Objectives is appropriate.
    \item \textbf{Q5:} The time allocated to complete the coursework is suitable.
    \item \textbf{Q6:} I am satisfied with the overall learning resources.
    \item \textbf{Q7:} Overall, I was satisfied with the quality of this course.
\end{itemize}
\\

\textbf{CLO Alignment} &
\begin{enumerate}[leftmargin=1.6em]
    \item Q1 $\rightarrow$ CLO1--CLO6
    \item Q2 $\rightarrow$ CLO1--CLO6
    \item Q3 $\rightarrow$ CLO1--CLO6
    \item Q4 $\rightarrow$ CLO1--CLO6
    \item Q5 $\rightarrow$ CLO1--CLO6
    \item Q6 $\rightarrow$ CLO1--CLO5
    \item Q7 $\rightarrow$ CLO1--CLO6
\end{enumerate}
\\

\end{tabular}
\end{table}

\subsection{Cumulative Alignment Evidence}

Table~\ref{tab:alignment_evidence} summarizes the alignment between each reflection cycle's key refinements, targeted CLOs, and the assessment evidence most directly reflecting their impact.
\begin{table}[h]
\caption{Reflection Cycle Refinements and Assessment Evidence}
\label{tab:alignment_evidence}
\centering
\begin{tabular}{p{2.7cm} p{4.5cm} p{1.2cm} p{3.75cm}}
\textbf{Activity} & \textbf{Key Refinements} & \textbf{Target CLO} & \textbf{Assessment Evidence} \\
\midrule
Course Content & CSSLP/SWEBOK/CyBOK benchmarking + lecture refinement to address gaps & CLO1--CLO5 & Curriculum mapping and content alignment analysis \\ \hline 
Tool-based Labs & Tool replacement + scenario evolution & CLO3--CLO5 & Assignments +34.8\% \newline (sem1$\to$sem3) \newline 68--73\% tool satisfaction   \\ \hline
Case Studies & Simplified scenarios + incorporating tool support  & CLO2--CLO3 & \text{Midterm +21.1\%} (sem1$\to$sem3) \\ \hline
Research Activities & Topics revision & CLO1-CLO5 & NA \\ \hline
Projects & Spec refinement + tool integration + peer review & CLO6 & Project 9.37$\to$9.67/10 (near ceiling) \newline \citet{perusall2025} evidence under collection \\  \hline
\end{tabular}
\vspace{2pt}
{\footnotesize sem1, sem2, and sem3 refer to semester 1, semester 2, and semester 3 of course delivery, respectively.}
\end{table} 

As shown in the table, a clear pattern emerges when comparing the scale of refinement to the scale of improvement. Tool based labs underwent the deepest redesign, replacing the entire tool set and evolving lab scenarios, and correspondingly produced the largest measured gain, a 34.8\% increase in assignment performance from Semester 1 to Semester 3, alongside strong student satisfaction of 68 to 72\%. Case studies followed a similar logic on a smaller scale: simplifying scenarios and introducing tool support yielded a 21.1\% increase in midterm performance over the same period, suggesting that reducing cognitive overload was the key lever for that activity type. 
Research activities, refined gradually through topic updates and task scaffolding rather than a single structural overhaul.
Projects tell a different story entirely: with scores already near ceiling at 9.67 out of 10, the original structure was clearly well aligned with CLO6 from early semesters, so refinements served to protect and slightly extend an already strong outcome rather than repair a weak one. Read together, these four cases suggest that the amount of assessment improvement is not arbitrary but tracks how much an activity actually needed to change, offering early evidence that structured reflection under constructive alignment targets refinement effort where it is most needed.

These findings support the central claim of this paper: constructive alignment principles, applied iteratively through structured reflection, provide a principled and effective approach to strengthening the theory–practice connection in undergraduate SSD education. The most substantial improvements are concentrated in the assignment and activity components, which most directly reflect experiential learning, while project scores demonstrate consistently high performance, indicating that the collaborative project structure was well aligned from the early stages of course delivery.
\section{Discussion}\label{discussion}

\subsection{\emph{How does constructive alignment guide the iterative design and refinement of experiential learning activities to bridge theory and practice in undergraduate SSD education?}}

The findings from the four reflection cycles, reported in Section~\ref{findings}, and supported by assessment evidence in Section~\ref{assessment} suggest that constructive alignment can support iterative activity design in three important ways. 

First, constructive alignment serves as a \textbf{diagnostic framework} for identifying problems in course design. When issues arise through student feedback, assessment outcomes, or instructor observations, the framework helps determine whether the problem lies in the learning outcomes, the learning activities, or the assessment tasks. For example, in the tool-based laboratory activities, the selected tools aligned with the intended learning outcomes at a conceptual level, but students faced practical difficulties using them. In the case study activities, the methodologies were appropriate, but the complexity of the cases prevented students from focusing on the intended concepts and skills. Using constructive alignment made it possible to identify the source of these problems systematically rather than relying solely on instructor judgment.

Second, constructive alignment provides a \textbf{basis for making refinement decisions}. Instead of modifying activities based only on student preferences or isolated feedback, changes can be guided by the need to restore alignment between learning outcomes, activities, and assessment. The revisions described in the reflection cycles followed this approach. Laboratory tools were replaced when they could not effectively support the intended outcomes. Case studies were simplified so that students could concentrate on applying the target methodologies. Research activities were structured to support higher-level analysis, and the peer-review process was redesigned to better develop the evaluative skills associated with CLO6. In each case, the goal was to strengthen the connection between what students were expected to learn, what they were asked to do, and how their learning was assessed.

Third, constructive alignment supports \textbf{continuous improvement} across iterations of the course. Because all refinements are made within the same framework, improvements in one activity can positively influence performance in other related activities. For instance, enhancements to laboratory exercises contributed to stronger project work because the tools introduced in the labs were later used in project phases. Similarly, improvements to the case study activities supported project tasks involving requirements engineering, where methods such as SQUARE-Lite and CORAS were applied. The steady improvement observed in activity and assignment performance suggests that the benefits of these refinements accumulated over time. This indicates that constructive alignment is most effective when learning activities are designed as interconnected parts of a coherent system rather than as separate instructional elements.

Overall, the results show that constructive alignment can be used not only as a course design principle but also as a practical framework for evaluating, refining, and continuously improving experiential learning activities that connect theoretical knowledge with professional practice in undergraduate SSD education.

\subsection{Transferable Design Principles for SSD Educators}

Five transferable design principles emerge from the reflection cycles, offering guidance to SSD educators designing or refining similar courses.

\textbf{Principle 1: Prioritize practical accessibility in tool selection alongside conceptual appropriateness.} A tool may align well with a CLO conceptually but still fail to support learning if it is difficult for students to access or use. Tool selection should consider cross-platform compatibility, ease of setup, and support for realistic, scenario-based activities, in addition to conceptual relevance. The six-tool framework developed in this course, covering all phases of the SDLC with web-based, cross-platform tools, provides a practical and replicable starting point for SSD educators.

\textbf{Principle 2: Match case study complexity to students' domain familiarity, not to methodological completeness.}
Although comprehensive, industry-based case studies may seem desirable, they are often difficult for students to engage with. When students are unfamiliar with the application domain, they spend more effort understanding the context than applying the intended methodology, reducing effective CLO achievement. Simpler case studies, supported by appropriate tools, consistently lead to better engagement with the methodology than more complex cases without such support. SSD educators should begin with familiar, relatable scenarios and introduce complexity gradually.

\textbf{Principle 3: Design research activities for currency, not just coverage.} In a field as rapidly evolving as SSD, research activities anchored to fixed topics can become misaligned with CLOs that require awareness of current threats and attack vectors. Updating group research topics each semester is a low-cost, high-impact way to maintain alignment with CLO1 across course iterations. Individual research tasks should also be explicitly scaffolded using established classification standards, such as CWE and OWASP, to promote analytical rather than descriptive thinking.

\textbf{Principle 4: Use structural mechanisms, not just instructions, to support collaborative CLOs.} Simply placing students in teams and assigning a project is not enough to achieve CLO6. Uneven participation, poor tool integration, and limited peer review between teams are common challenges that need to be addressed through course design. In this study, four mechanisms were used to support collaboration: mandatory peer review within teams, clear tool requirements built into each project phase, structured review criteria for inter-team feedback, and annotation-based peer review through Perusall. Each mechanism addresses a different collaboration challenge, and together they provide a structured approach for achieving CLO6.

\textbf{Principle 5: Benchmark course content against professional standards to surface curricular gaps.} Comparing course content against established frameworks such as CSSLP, SWEBOK, and CyBOK revealed underrepresented areas, such as secure deployment management, that might otherwise go unnoticed within a self-contained curriculum review. These benchmarking results informed course content refinements by strengthening coverage of identified gaps and ensuring that learning activities reflected current professional expectations. This benchmarking exercise is itself a form of constructive alignment, verifying that CLOs remain current against professional expectations rather than only internal course history.

\subsection{Contribution to Constructive Alignment Research}
Beyond SSD education, this paper makes a methodological contribution to constructive alignment research. The structured reflection framework, applied across four activity types, examines the initial design intent, challenges encountered, refinement decisions, and evidence of improved alignment. This framework provides a replicable approach for computing educators seeking to systematically evaluate and iteratively refine the alignment between CLOs, learning activities, and assessments across different domains.

Existing constructive alignment literature documents the framework's design principles and demonstrates its effectiveness in cross-sectional course evaluations~\cite{biggs2011teaching}.

This paper extends the existing literature by demonstrating how constructive alignment can support continuous course improvement over time. Rather than serving only as a one-time course design framework, it can guide iterative refinement across successive course offerings, with alignment strengthening as learning activities are progressively refined. This longitudinal perspective is particularly relevant for computing education in rapidly evolving domains, where courses must continuously adapt to emerging technologies, threats, and industry practices.

\subsection{Limitations}

Several limitations should be acknowledged.

\textbf{Retrospective design.} The reflection cycles are retrospective analyses of decisions made across three semesters rather than prospectively designed research interventions. While grounded in observable evidence, the retrospective nature introduces the possibility that causal attributions between specific refinements and observed improvements are influenced by hindsight. Future research employing prospective designs with controlled intervention conditions would strengthen causal claims.

\textbf{Single course context.} Findings are derived from a single course at one institution with a specific student population. While the constructive alignment framework provides a generalizable analytical lens, specific refinement decisions, particularly tool selections and case study choices, reflect contextual factors including available infrastructure and student technical backgrounds that may differ elsewhere. Replication studies across different institutional contexts would strengthen generalizability.

\textbf{Assessment data scope.} Assessment outcome evidence, while covering all three semesters of course delivery, is based on a modest sample size (65 students total across three sections). A larger, multi-cohort dataset would provide stronger longitudinal evidence of alignment improvement.

\textbf{Student feedback granularity.} The student feedback instrument captures overall course satisfaction but does not isolate the contribution of specific activity types to student learning. A more granular instrument that evaluates each activity type separately would provide stronger evidence linking specific refinements to improvements in the intended learning outcomes. The introduction of \citet{perusall2025} as a document-based peer review platform is a step in this direction. It enables students to provide annotations directly on project reports, making it possible to capture review quality for each project phase and each team. These data are currently being collected in the ongoing semester.

\section{Conclusion}\label{conclu}

This paper applied constructive alignment to iteratively design and evaluate experiential learning activities in an undergraduate SSD course across three semesters. Structured reflection on tool-based labs, case studies, research activities, and projects, supported by assessment outcomes, showed that iterative refinement improved alignment and student achievement, particularly in experiential assessments and sustained CLO6 performance.
Five transferable design principles emerged for SSD educators: prioritizing practical accessibility in tool selection, matching case study complexity to domain familiarity, designing research activities for currency rather than coverage, using structural mechanisms to achieve collaborative CLOs, and benchmarking course content against professional standards to surface curricular gaps. The reflection framework also provides a replicable approach for iterative constructive alignment in computing education.

Future work will evaluate prospective refinement interventions, including Perusall-based annotation review, develop activity-specific student feedback instruments, and validate the framework across different institutional contexts.

\bibliographystyle{ACM-Reference-Format}
\bibliography{biblio}

@book{lund2010model,
  title={Model-driven risk analysis: the CORAS approach},
  author={Lund, Mass Soldal and Solhaug, Bj{\o}rnar and St{\o}len, Ketil},
  year={2010},
  publisher={Springer Science \& Business Media}
}

@incollection{lund2011risk,
  title={Risk analysis of changing and evolving systems using CORAS},
  author={Lund, Mass Soldal and Solhaug, Bj{\o}rnar and St{\o}len, Ketil},
  booktitle={International School on Foundations of Security Analysis and Design},
  pages={231--274},
  year={2011},
  publisher={Springer}
}

@incollection{lund2011guided,
  title={A guided tour of the CORAS method},
  author={Lund, Mass Soldal and Solhaug, Bj{\o}rnar and St{\o}len, Ketil},
  booktitle={Model-driven risk analysis: The CORAS approach},
  pages={23--43},
  year={2011},
  publisher={Springer}
}

@misc{CorasTool,
  title        = {The CORAS Method},
  howpublished = {\url{https://coras.tools/}},
  note         = {Accessed: YYYY-MM-DD},
  year         = {2025}
}

@techreport{Mead2005_SQUARE,
  author      = {Nancy R. Mead and Eric Hough and Ted Stehney II},
  title       = {Security Quality Requirements Engineering (SQUARE) Methodology},
  institution = {Carnegie Mellon University, Software Engineering Institute},
  number      = {CMU/SEI-2005-TR-009},
  year        = {2005},
  url         = {https://resources.sei.cmu.edu/asset_files/TechnicalReport/2005_005_001_14594.pdf},
  note        = {Accessed: YYYY-MM-DD}
}

@techreport{Mead2012_SQUARELite,
  author      = {Nancy R. Mead and Andrew Faust},
  title       = {SQUARE-Lite: Case Study on VADSoft Project},
  institution = {Carnegie Mellon University, Software Engineering Institute},
  number      = {CMU/SEI-2012-TN-016},
  year        = {2012},
  url         = {https://resources.sei.cmu.edu/asset_files/TechnicalNote/2012_004_001_29036.pdf},
  note        = {Accessed: YYYY-MM-DD}
}

@article{alexander2003misuse,
  title={Misuse cases: Use cases with hostile intent},
  author={Alexander, Ian},
  journal={IEEE software},
  volume={20},
  number={1},
  pages={58--66},
  year={2003},
  publisher={IEEE}
}

@book{paul2013csslp,
  title     = {Official (ISC)\^{2} Guide to the CSSLP CBK},
  author    = {Paul, Mano},
  year      = {2013},
  publisher = {CRC Press},
  isbn      = {978-1466578969}
}

@misc{cybok2021,
  title       = {The Cyber Security Body of Knowledge (CyBOK) Version 1.1},
  author      = {Newhouse, Steven and Rashid, Awais and Chivers, Howard and van Moorsel, Aad and others},
  year        = {2021},
  howpublished= {University of Bristol},
  url         = {https://www.cybok.org/media/downloads/CyBOK_v1.1.pdf}
}

@book{swebok2021,
  title     = {Guide to the Software Engineering Body of Knowledge (SWEBOK V4.0)},
  author    = {{IEEE Computer Society}},
  year      = {2021},
  publisher = {IEEE},
  url       = {https://swebokwiki.org/SWEBOK:Guide_to_the_Software_Engineering_Body_of_Knowledge}
}

@inproceedings{10.1145/1231047.1231052,
author = {Walden, James and Frank, Charles E.},
title = {Secure software engineering teaching modules},
year = {2006},
isbn = {1595934375},
publisher = {Association for Computing Machinery},
address = {New York, NY, USA},
url = {https://doi.org/10.1145/1231047.1231052},
doi = {10.1145/1231047.1231052},
booktitle = {Proceedings of the 3rd Annual Conference on Information Security Curriculum Development},
pages = {19–23},
numpages = {5},
location = {Kennesaw, Georgia},
series = {InfoSecCD '06}
}

@article{mcmanus2018security,
  title={Security by design: teaching secure software design and development techniques},
  author={McManus, John},
  journal={Journal of Computing Sciences in Colleges},
  volume={33},
  number={3},
  pages={75--82},
  year={2018},
  publisher={Consortium for Computing Sciences in Colleges}
}

@inproceedings{10.1145/1536274.1536308,
  title={Training$\ne$ education: putting secure software engineering back in the classroom},
  author={Stamat, Michael L and Humphries, Jeffrey W},
  booktitle={Proceedings of the 14th Western Canadian Conference on Computing Education},
  pages={116--123},
  year={2009}
}

@article{yuan2016secure,
  title={Secure software engineering education: Knowledge area, curriculum and resources},
  author={Yuan, Xiaohong and Yang, Li and Jones, Bilan and Yu, Huiming and Chu, Bei-Tseng},
  journal={Journal of Cybersecurity Education, Research and Practice},
  volume={2016},
  number={1},
  pages={3},
  year={2016}
}

@INPROCEEDINGS{8659217,
  author={Qian, Kai and Lo, Dan and Parizi, Reza and Wu, Fan and Agu, Emmanuel and Chu, Bei-Tseng},
  booktitle={2018 IEEE Frontiers in Education Conference (FIE)}, 
  title={Authentic Learning Secure Software Development (SSD) in Computing Education}, 
  year={2018},
  volume={},
  number={},
  pages={1-9},
  doi={10.1109/FIE.2018.8659217}}

@book{allen2008software,
  title={Software security engineering},
  author={Allen, Julia H and Barnum, Sean and Ellison, Robert J and McGraw, Gary and Mead, Nancy R},
  year={2008},
  publisher={Pearson India}
}

@book{clarke2009sql,
  title={SQL injection attacks and defense},
  author={Clarke-Salt, Justin},
  year={2009},
  publisher={Elsevier}
}

@techreport{endler2002evolution,
  title={The evolution of cross site scripting attacks},
  author={Endler, David},
  year={2002},
  institution={Technical report, iDEFENSE Labs}
}

@inproceedings{romero2009later,
  title={Later stages support for security requirements},
  author={Romero-Mariona, Jose and Ziv, Hadar and Richardson, Debra J},
  booktitle={The Fifth Richard Tapia Celebration of Diversity in Computing Conference: Intellect, Initiatives, Insight, and Innovations},
  pages={103--107},
  year={2009}
}

@misc{bostonuniv2025msssd,
  author = {{Boston University}},
  title = {MS in Software Development},
  year = {2025},
  url = {https://www.bu.edu/academics/met/programs/computer-science/ms-in-software-development/}
}

@misc{radforduniv2025cis,
  author = {{Radford University}},
  title = {Center for Information Security},
  year = {2025},
  url = {https://www.radford.edu/artis-college-science-technology/school-of-computing-and-information-sciences/center-for-information-security/index.html}
}

@misc{unisa2025securityfoundations,
  author = {{University of South Australia}},
  title = {Security Foundations Course},
  year = {2025},
  url = {https://study.unisa.edu.au/courses/172210/2025}
}

@book{whitman2009principles,
  title={Principles of information security},
  author={Whitman, Michael E and Mattord, Herbert J and others},
  year={2009},
  publisher={Thomson Course Technology Boston, MA}
}

@article{scandariato2015descriptive,
  title={A descriptive study of Microsoft’s threat modeling technique},
  author={Scandariato, Riccardo and Wuyts, Kim and Joosen, Wouter},
  journal={Requirements Engineering},
  volume={20},
  number={2},
  pages={163--180},
  year={2015},
  publisher={Springer}
}

@article{theisen2018attack,
  title={Attack surface definitions: A systematic literature review},
  author={Theisen, Christopher and Munaiah, Nuthan and Al-Zyoud, Mahran and Carver, Jeffrey C and Meneely, Andrew and Williams, Laurie},
  journal={Information and Software Technology},
  volume={104},
  pages={94--103},
  year={2018},
  publisher={Elsevier}
}

@article{clark2021trust,
  title={Trust zones: A path to a more secure internet infrastructure},
  author={Clark, David and Claffy, KC},
  journal={Journal of Information Policy},
  volume={11},
  pages={26--62},
  year={2021},
  publisher={Pennsylvania State University Press}
}

@article{ebad2022exploring,
  title={Exploring how to apply secure software design principles},
  author={Ebad, Shouki A},
  journal={IEEE Access},
  volume={10},
  pages={128983--128993},
  year={2022},
  publisher={IEEE}
}

@article{shen2023empirical,
  title={An empirical study on the use of static analysis tools in open source embedded software},
  author={Shen, Mingjie and Pillai, Akul and Yuan, Brian A and Davis, James C and Machiry, Aravind},
  journal={arXiv preprint arXiv:2310.00205},
  year={2023}
}

@article{peterson2020dynamic,
  title={Dynamic application security testing: DAST basics},
  author={Peterson, Julie},
  journal={Whitesourcesoftware. Com. https://resources. whitesourcesoftware. com/blogwhitesource/dast-dynamic-application-security-testing.(Accessed July 27th, 2022)},
  year={2020}
}

@book{biggs2011teaching,
  title     = {Teaching for Quality Learning at University},
  author    = {Biggs, John and Tang, Catherine},
  edition   = {4th},
  year      = {2011},
  publisher = {McGraw-Hill/Open University Press},
  address   = {Maidenhead, UK}
}

@book{yin2018case,
  title     = {Case Study Research and Applications: Design and Methods},
  author    = {Yin, Robert K.},
  edition   = {6th},
  year      = {2018},
  publisher = {SAGE Publications},
  address   = {Thousand Oaks, CA}
}

@book{schn1983reflective,
  title     = {The Reflective Practitioner: How Professionals Think in Action},
  author    = {Sch\"{o}n, Donald A.},
  year      = {1983},
  publisher = {Basic Books},
  address   = {New York, NY}
}

@inproceedings{anwar2020modeling,
  title     = {Modeling security threats for smart cities: A STRIDE-based approach},
  author    = {Anwar, Muhammad Naveed and Nazir, Muhammad and Ansari, Asim Munir},
  booktitle = {Smart Cities -- Opportunities and Challenges: Select Proceedings of ICSC 2019},
  pages     = {387--396},
  year      = {2020},
  publisher = {Springer Singapore},
  address   = {Singapore}
}

@misc{perusall2025,
  title        = {Perusall: Social Annotation Platform},
  author       = {{Perusall}},
  year         = {2025},
  howpublished = {\url{https://www.perusall.com}},
  note         = {Accessed: YYYY-MM-DD}
}

@inproceedings{cain2016reflections,
  title={Reflections on applying constructive alignment with formative feedback for teaching introductory programming and software architecture},
  author={Cain, Andrew and Babar, Muhammad Ali},
  booktitle={Proceedings of the 38th International Conference on Software Engineering Companion},
  pages={336--345},
  year={2016}
}

@inproceedings{linhuber2023constructive,
  title={Constructive alignment in modern computing education: An open-source computer-based examination system},
  author={Linhuber, Matthias and Bernius, Jan Philip and Krusche, Stephan},
  booktitle={Proceedings of the 23rd Koli Calling International Conference on Computing Education Research},
  pages={1--11},
  year={2023}
}

@book{kolb2014experiential,
  title={Experiential learning: Experience as the source of learning and development},
  author={Kolb, David A},
  year={2014},
  publisher={FT press}
}

@inproceedings{chatley2017lean,
  title={Lean learning-applying lean techniques to improve software engineering education},
  author={Chatley, Robert and Field, Tony},
  booktitle={2017 IEEE/ACM 39th International Conference on Software Engineering: Software Engineering Education and Training Track (ICSE-SEET)},
  pages={117--126},
  year={2017},
  organization={IEEE}
}

@incollection{sedelmaier2018practicing,
  title={Practicing soft skills in software engineering: A project-based didactical approach},
  author={Sedelmaier, Yvonne and Landes, Dieter},
  booktitle={Computer Systems and Software Engineering: Concepts, Methodologies, Tools, and Applications},
  pages={232--252},
  year={2018},
  publisher={IGI Global Scientific Publishing}
}

@inproceedings{hilburn2007case,
  title={A case for software engineering},
  author={Hilburn, Thomas B and Towhidnejad, Massood},
  booktitle={20th Conference on Software Engineering Education \& Training (CSEET'07)},
  pages={107--114},
  year={2007},
  organization={IEEE}
}

@article{nowostawski2018gamifying,
  title={Gamifying research in software engineering},
  author={Nowostawski, Mariusz and McCallum, Simon and Mishra, Deepti},
  journal={Computer Applications in Engineering Education},
  volume={26},
  number={5},
  pages={1641--1652},
  year={2018},
  publisher={Wiley Online Library}
}

\end{document}